# Energy Flow Visualization: A Vertical Sankey Focus on Sector Coupling and Service Delivery

Addison Thalhamer[1], Gabriel Lopez[2], Katie Carney[1], Eliza Hotchkiss[1], Christian Breyer[2], Mark F. Ruth[1], Nancy M. Haegel[1]

1 National Laboratory of the Rockies, Golden, CO, USA 80401
2 Lappeenranta-Lahti University of Technology (LUT), Lappeenranta, Finland

## Abstract

Energy systems, nationally or globally, are simultaneously dynamic and highly entrenched. They are large, complex, and critical to every nation’s economy and security, but most also respond to evolving supplies and demand. As systems change and grow over time, one sees new demand pulls, shifts in primary energy sources, and variations in the role of intermediate energy carriers. Approaches to visualization, which can inform and influence thinking, should also evolve. We present an approach to visualization of the US energy system that focuses on the delivery of energy services and the efficiency of delivering those services. Thus, we present energy flows not primarily as flowing in reading order from the primary energy side, but rather as culminating as work/demand delivery, focusing on the demand for energy services and the ability to meet those with a range of primary energy sources. This represents a contrast from a “replacement assumption” that frames future needs primarily in terms of growing and/or replacing existing fuel sources with a framework that asks what services must be delivered and assesses integrated options for doing so. We illustrate this approach with two examples that bookend the range of energy sector scenarios - actual US 2025 data from EIA and a highly electrified 2050 scenario from the LUT Energy System Transition Model applied to the US. We calculate overall efficiencies for these and two other examples from the EIA’s 2026 Annual Energy Outlook (AEO), highlighting the impacts of electrification in overall system efficiency, system design, and societal investment.

# Introduction

Energy use in the United States has changed concurrently with societal development [1]. Almost all the energy used in the early part of U.S. history was biomass (primarily wood) which was burned for heating and cooking. In the mid-$19^{th}$ century, use of coal increased as the nation industrialized and in 1885 the use of coal surpassed that of biomass. Crude oil and natural gas grew as energy sources for transportation, electricity generation, and chemical production during the first half of the $20^{th}$ century. Since that time, advanced energy technologies such as nuclear and renewable electricity (predominately hydropower, solar, and wind) contributions have grown [2]. These supply side changes can be correlated with historical demand developments, such as the rise of industrialization, the mass production of automobiles, and post-World War II (WWII) economic development (Fig. 1a).

Similar evolution of primary sources also occurred within the electricity sector in the post-WWII era (Fig. 1b). Coal was the primary electricity generating fuel for an extended period, but natural gas, which began growing significantly in the 1990s, became the largest contributor to US electricity generation in recent years. In 2025, natural gas generated 1943 TWh of US electricity, followed by combined solar and wind (862 TWh), nuclear (826 TWh), and coal (804 TWh). The fractional consumption of electricity as part of US total energy supply has also grown steadily over that period, from ~3.4% in 1950 to ~18% in 2025. Such primary resource shifts will continue, driven by the relative costs and technology development, while at the same time new demand pulls, such as the growth of artificial intelligence and data centers, can lead quickly to increased direct electricity demands.

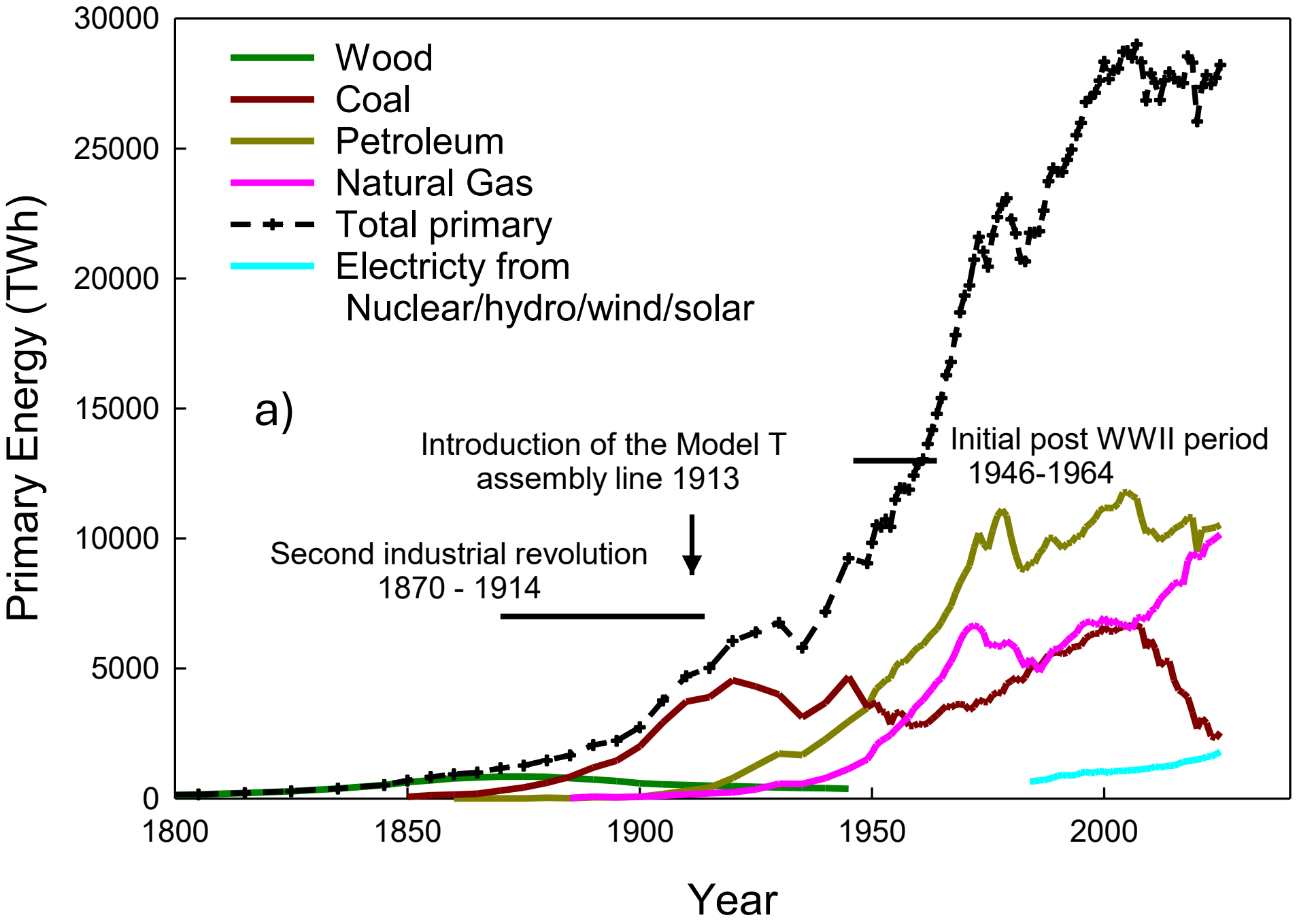

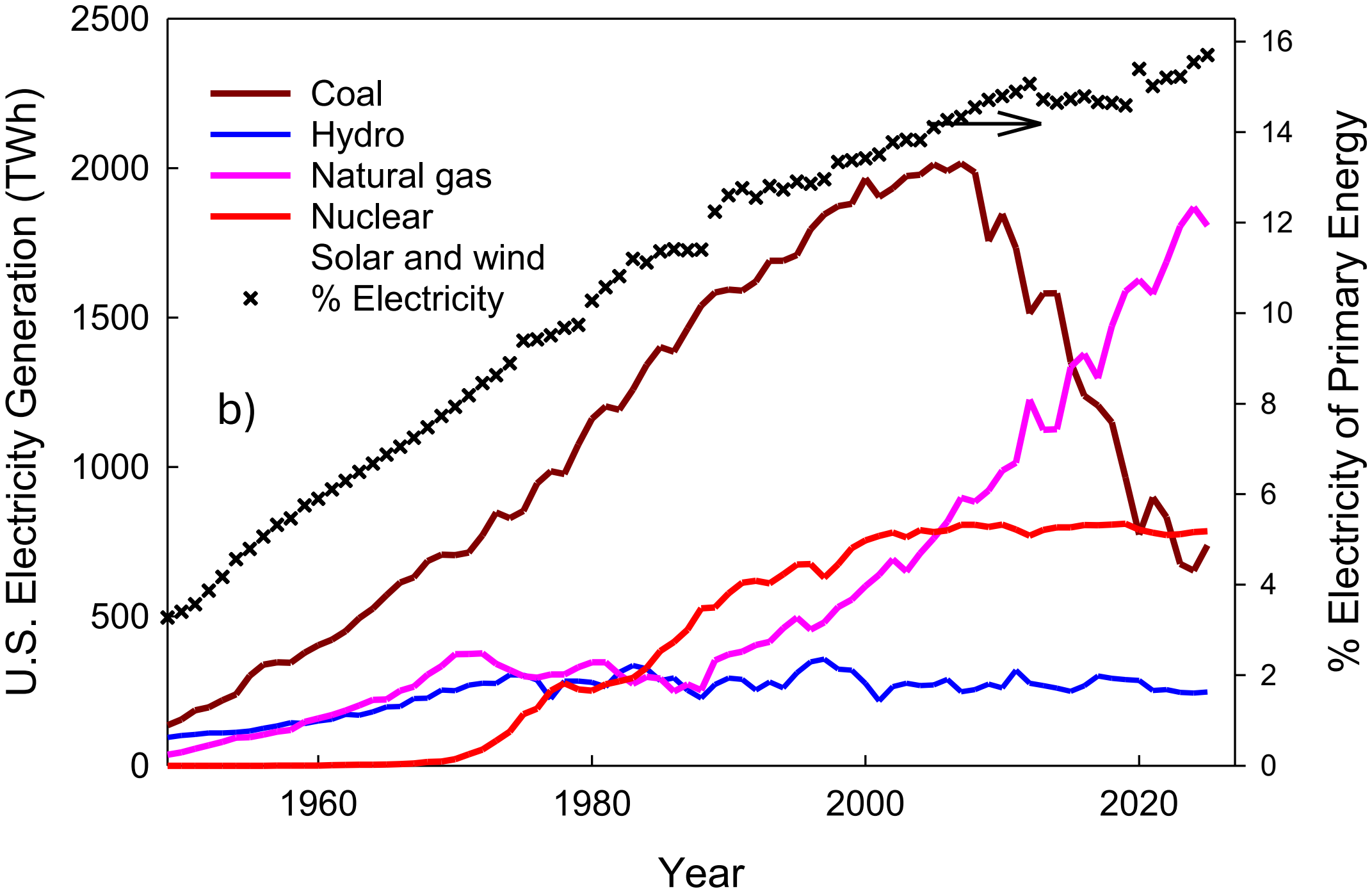

Fig. 1. a) Examples of variations in primary energy sources in TWh for the U.S. from 1800 to 2025; b) Fuel sources for electricity production in TWh in the U.S. from 1950 to 2025 and electricity as a percentage of primary energy consumption (right axis). Data from EIA Table D1 Estimated Primary Energy Consumption in the U.S., Selected Years, 1635-1945 and updated from EIA Table 1.3 Primary Energy Consumption by Source and Table 7.2 Electricity Net Generation

Visualizations of the energy system influence how society considers services, supply impacts and risks at a broad system level. In 1898, Matthew Sankey led an effort to illustrate energy flows in steam engines, using arrows to reflect quantity and flow directions [3]. Sankey and colleagues took an approach built upon an 1869 graphic by Charles Minard displaying the 1812 advance and retreat of Napoleon’s army into Russia [4], using flow lines to represent the magnitude and motion of troops. Today, the best-known Sankey diagrams for visualizing the US energy system, dating back to the mid-1970s, have been produced and stewarded by the U.S. Department of Energy’s Lawrence Livermore National Laboratory (LLNL) [5]. LLNL has also produced Sankey diagrams reporting carbon and water flows [6,7]. Other organizations, such as the International Energy Agency (IEA), provide global information, though they may aggregate the energy sector differently [8]. Other energy Sankey diagrams provide different levels of detail and aggregate the energy sector differently. For example, Otherlab was funded in 2017-2018 by ARPA-E to produce a higher-resolution, interactive Sankey diagram of the U.S. energy system [9]. Sankey diagrams are also used for a range of visualizations beyond energy, such as cash flows [10], materials flows [11], and supply chains [12].

LLNL’s Sankey diagrams for the United States are based on left to right flows from primary energy sources to end-use sectors, motivating the observer to focus on the relative magnitudes of primary energy sources and understand what primary energy resources support various end uses, traditionally grouped as transportation, industry and residential and commercial buildings. These diagrams are historically tied to a fossil fuel-based energy system with units of Quads/British Thermal Units (Btus), reflecting the largest sources of primary energy. Most other examples followed a similar approach, though IEA transitioned, in 2021 in its World Energy Outlook (WEO) and in its most recent presentation of energy system Sankey diagrams, to exajoules or petajoules (EJ or PJ) as their base unit.

Changes to the energy system can come from both the supply and demand (push or pull) sides. The last ten years, for example, have seen changes in the push side - dramatic growth of solar photovoltaics (PV) and wind power as generation sources for electricity. In the US, the contribution from utility-scale PV increased from 39 TWh in 2015 to 393 TWh in 2025, over a factor of ten (900+%), while national electricity demand rose from 4350 TWh (2015) to 4772 TWh (2025), an increase of ~10% [13]. In the last few years, there have been numerous predictions for significant future increases in electricity demand, driven by the growth of data centers and demand for AI/ML services [14-16].

With expected growth in the demand for electricity, coupled with increasing electrification of sectors such as transportation or building heating/cooling, multiple studies are assessing the implications and identifying a “systemic shift from heat-producing to work-producing energy sources” [17, 18]. The fundamental limitation from the $2^{nd}$ law of thermodynamics on the efficiency of thermal generation (i.e., the Carnot cycle limit) has been central for so long that it is often taken for granted at the full system level. The potential evolution to increased electrification without intermediate heat generation has an especially significant impact in the transportation or building heating sectors. Thus, it may be helpful to think of energy flows not primarily as emerging from the primary energy side, but rather as ***culminating*** on the work/demand side, focusing on the demand for energy services and the ability to meet those with a range of primary energy sources, based on availability, efficiency, affordability and reliability.

This represents a contrast from a “replacement assumption” that frames future needs solely in terms of growing and/or replacing existing fuel sources with a framework that asks what services must be delivered and assesses the multiple and integrated options for doing so. In addition, traditional energy security frameworks focus on the energy supply of nations, an approach that often overlooks impacts of energy efficiency, energy burden, and scales of vulnerabilities in meeting societal energy needs [19-21]. New research has applied accounting models using physical energy flows to calculate conversion efficiencies through energy systems from primary to useful energy for specific end uses, such as thermal comfort in buildings and transportation [21]. This approach allows for assessing change in a reverse order, from useful to final to primary energy, indicating how demand-side management or efficiency to provide low-temperature heat or useful energy could impact primary energy balance.

If one considers a world with electricity as a growing, and perhaps majority energy carrier as projected by a growing number of scenarios [17,22,23], then TWh would become an increasingly central energy unit [24]. The choice of baseline unit for an energy diagram and/or standard reporting is important and has varied with time (historically coal equivalent units, and then Btu or Million Tonnes of Oil Equivalent (Mtoe)), driven by the dominant source of primary energy. While interconversion from, for example, Btus to exajoules to TWh, is in principle straight forward, in practice it can lead to some interesting subtleties. For example, it was only in the AEO 2025 that the US EIA, following 2023 changes in approach in the Monthly Energy Review (MER) and the Energy Institute in their 2025 $74^{th}$ Statistical Review of World Energy, moved away from the use of “fossil equivalents” for reporting the magnitude of primary energy contributions of PV, wind power, hydropower, and geothermal energy [25,26]. This change, motivated in part by the growth of renewable energy sources worldwide, received limited attention, but created obvious discontinuities (e.g., in calculating levels of electrification) in historical data sets and assessments.

An end-use focused approach has not historically been widely applied to the creation of Sankey diagrams but could prove insightful as a complement to existing approaches in comparing and evaluating future scenarios, as well as understanding today’s baseline. In this study, we present a different formulation of the energy flow Sankey diagram for two scenarios: 1) the 2025 US energy system, based on data in the 2026 EIA AEO and 2) a scenario for a highly electrified 2050 system based on the LUT Energy System Transition Model (LUT-ESTM) covering a wide range of energy/industry demand with high data granularity. We compare overall efficiencies and highlight the role of sector coupling and emerging energy carriers as ways to understand and evaluate a range of future scenarios and to highlight both the advantages and the challenges of end-use focused approaches. This work offers a novel contribution by reframing the Sankey diagrams as vertically structured visualizations, demonstrating how the form can evolve to represent emerging technologies, intermediate energy carriers, more granular understanding of energy loss, system complexities, and particularly end-service delivery in modern energy systems.

## Methods

In order to apply a common approach to the visualization of highly varying scenarios, we identified three levels of data aggregation:

1) Delivered energy *services*, reported within utilization categories of buildings, industry and transportation
2) Intermediate energy *carriers*, identified as electricity transmitted via the grid, electrolytic hydrogen, other intermediate fuels (such as diesel and distillate fuel oil, jet fuel, motor gasoline, and other refined petroleum fuels, dry natural gas, natural gas liquids), and storage
3) Primary energy *sources*, broken out as crude oil, fossil/natural gas, coal, nuclear, biomass, solar, wind, hydropower, and geothermal

To create our Sankey diagrams, we used detailed data sets from two sources that bookend the range of scenarios for the U.S. Energy system: ( 1) the U.S. Energy Information Administration (EIA) State energy data system for 2025 as reported in the 2026 AEO [27] ; and 2) the Best Policy Scenario from the LUT Energy System Transition Model (LUT-ESTM). This scenario represents reaching a high electrification and renewables pathway for the U.S. and Canada by 2050 [28], excluding any new nuclear capability. Data from these sources were organized into the categories above. We then calculated a set of end-use efficiency indicators in four areas:

- Passenger input kWh per passenger mile
- Freight input kWh per ton mile
- Residential building kWh per square foot
- Commercial building kWh per square foot

End-use metrics were compared against the total input energies to determine the overall efficiencies of each sector in terms of converting energy to a final “product” or service. Residential building efficiency was determined by dividing the total energy consumption of residential buildings by the total residential square footage reported by the AEO. The same method was used for commercial building efficiency, using the reported total commercial square footage from the AEO against commercial building energy consumption.

The transportation end service values were derived based on input energies per transportation mode from each scenario and their respective “tank-to-wheel” efficiencies, or how efficiently each vehicle type converts fuel energy to movement. Both the LUT-ESTM and AEO reported the consumed energy (inclusive of losses) across road, rail, maritime, and aviation transportation types to meet simulated and actual demand, respectively. While these reports provided the input energy required to satisfy transportation energy consumption, the actual output “usable” energy of each vehicle needed to be measured against its efficiency transforming that input energy into movement, versus what's lost as heat in the conversion process. Losses and usable energy were derived by multiplying the input energy of each transportation mode (e.g., combustion, electric, hybrid, and various fuel types across each sector) by its average conversion or “tank-to-wheel” efficiency, sourced from various reports and studies. These values are difficult to model as they depend on both engine and driving characteristics and vary by instantaneous speed and power. Typically, these parameters are studied through simulated drive cycles, but average or reported conversion efficiencies and their sources are presented in Table 1 as best estimates to enable estimation of usable energy to motion. This output or usable energy divided by the modeled demand in passenger miles or ton miles for freight yielded the energy efficiency of the individual modes within the transportation sector.

| Power Source | Transportation Mode | Average efficiency (reference) |
| --- | --- | --- |
| Internal combustion engine | LDV, MDV, HDV, Motorcycle, Bus | 20% (a) |
| Internal combustion engine | LDV, MDV, HDV, Motorcycle, Bus | 24% (b) |
| Battery (electric) | LDV, MDV, HDV, Motorcycle, Bus | 83% (c) |
| Plug in hybrid (electric/gasoline) | LDV, MDV, HDV, Motorcycle, Bus | 31% (d) |
| Fuel cell (hydrogen) | LDV | 60% (e) |
| Fuel cell (hydrogen) | Bus | 65% (f) |
| Fuel cell (hydrogen) | HDV, MDV | 36% (g) |
| Natural gas | MDV, HDV, Bus | 24% (h) |
| Diesel | Passenger/freight rail | 38% (i) |
| Gasoline/diesel | Maritime | 49% (j) |
| Liquid hydrogen | Maritime | 52% (k) |
| Liquid natural gas | Maritime | 43% (l) |
| Ammonia | Maritime | 52% (m) |
| Methanol | Maritime | 50% (n) |
| Jet fuel | Aviation | 33% (o) |
| Electric | Aviation | 73% (p) |
| Liquid hydrogen | Aviation | 45% (q) |

Table 1. Estimated average tank-to-wheel efficiencies for various engine/power sources and transportation modes. Definitions as follows: LDV – light duty vehicle; HDV – heavy duty vehicle; MDV – medium duty vehicle. Links to references are presented in the Supplemental Section Table 1A.

## Focus on energy service delivery

Traditional energy Sankey diagrams are typically drawn horizontally, corresponding with left to right reading. Flows are represented from left (primary energy sources) to right (end uses) in a clear intuitive sequence that mirrors how energy systems are commonly conceptualized. Their structure consists of proportional flow bans that split, merge, or narrow as they move across the page, depicting conversions, losses and transfers within the system.

Here, we make a shift to a vertical orientation to emphasize the main objective of delivering energy services. A range of primary energy sources serve as the base of the system and feed varying contributions of intermediate energy carriers, all with the goal to deliver services in the form of consumption in the built environment, industrial production, and transportation.

Fig. 2 illustrates a current (2025) baseline for the United States. As had been the case in the US in the prior decade, transportation was the largest energy end use, with ~7,900 TWh representing 37% of end use demand, followed closely by the industrial sector (~7,500 TWh, 35%) and then building energy use, including both commercial and residential (~6,200 TWh, 29%). Fuels derived from crude oil, natural gas, and electricity produced via thermal generation driven by natural gas, nuclear and coal are the dominant energy carriers. Electricity storage plays a very minor role.

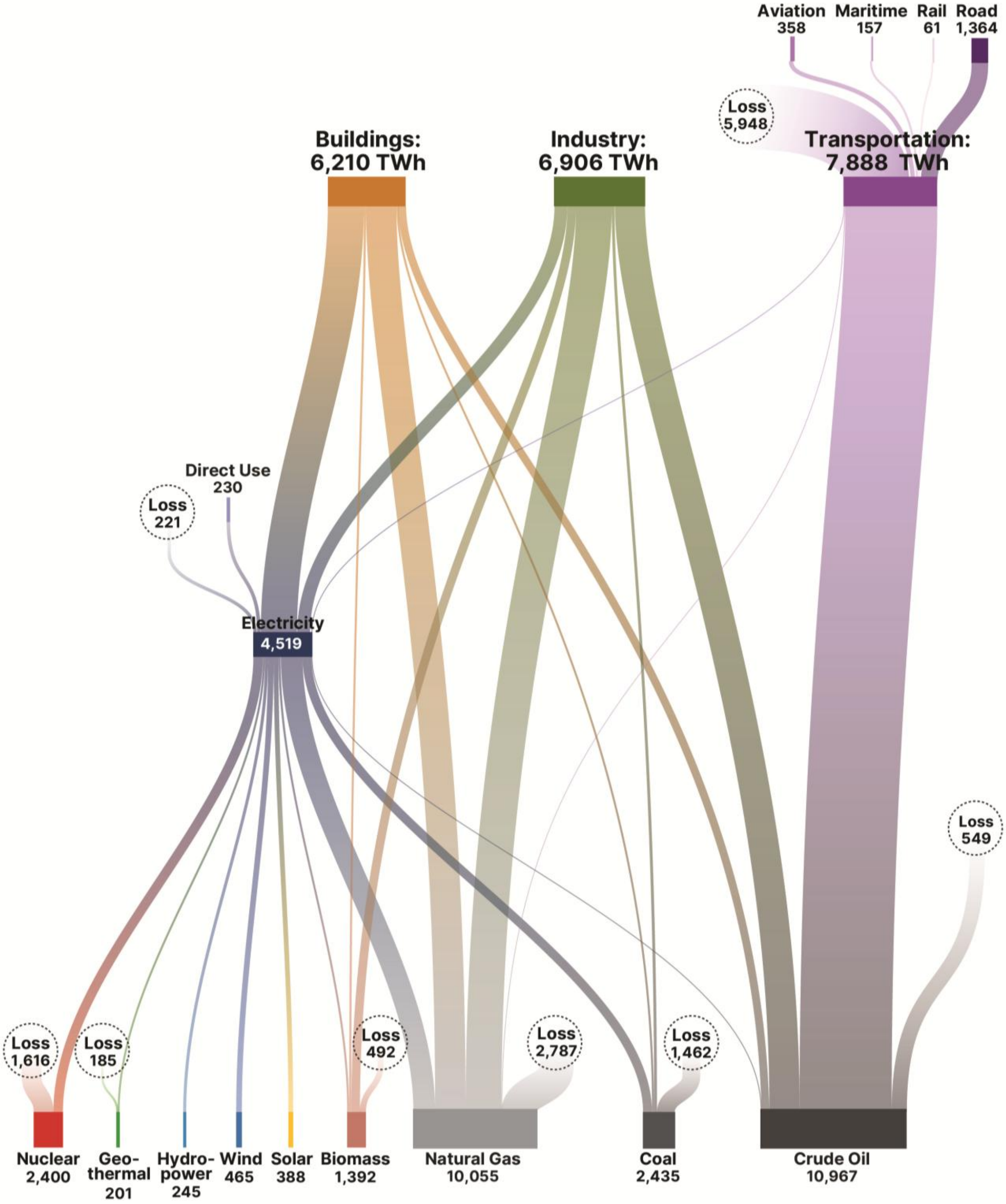

Fig. 2. End-use services Sankey diagram for the US 2025 energy system, based on data from the EIA 2026 Annual Energy Outlook. All units are TWh.

Using the same Sankey structure, Fig. 3 presents an example of the impact of a high degree of electrification and sector coupling in a 2050 future US scenario from the LUT-ESTM model. This scenario model includes a wide range of technologies and is hourly resolved. It incorporates the power-to-X concept, where processes that transfer electrical energy into fuels, chemical production or heat play key roles. Further details can be found in [26] and references therein. For this scenario, the US and Canada were divided into 4 macro regions and 16 micro regions. Electricity and e-fuel trade between macroregions were provided as exogenous inputs to microregion simulations. Trading between micro regions were optimized endogenously. Based on demand scenarios from various governmental and non-governmental sources, the model simulates a cost-optimized path to fully domestic US 100% renewable energy, with a range of assumptions regarding cost, land use, and operations with micro regions, etc. as described in [29,30].

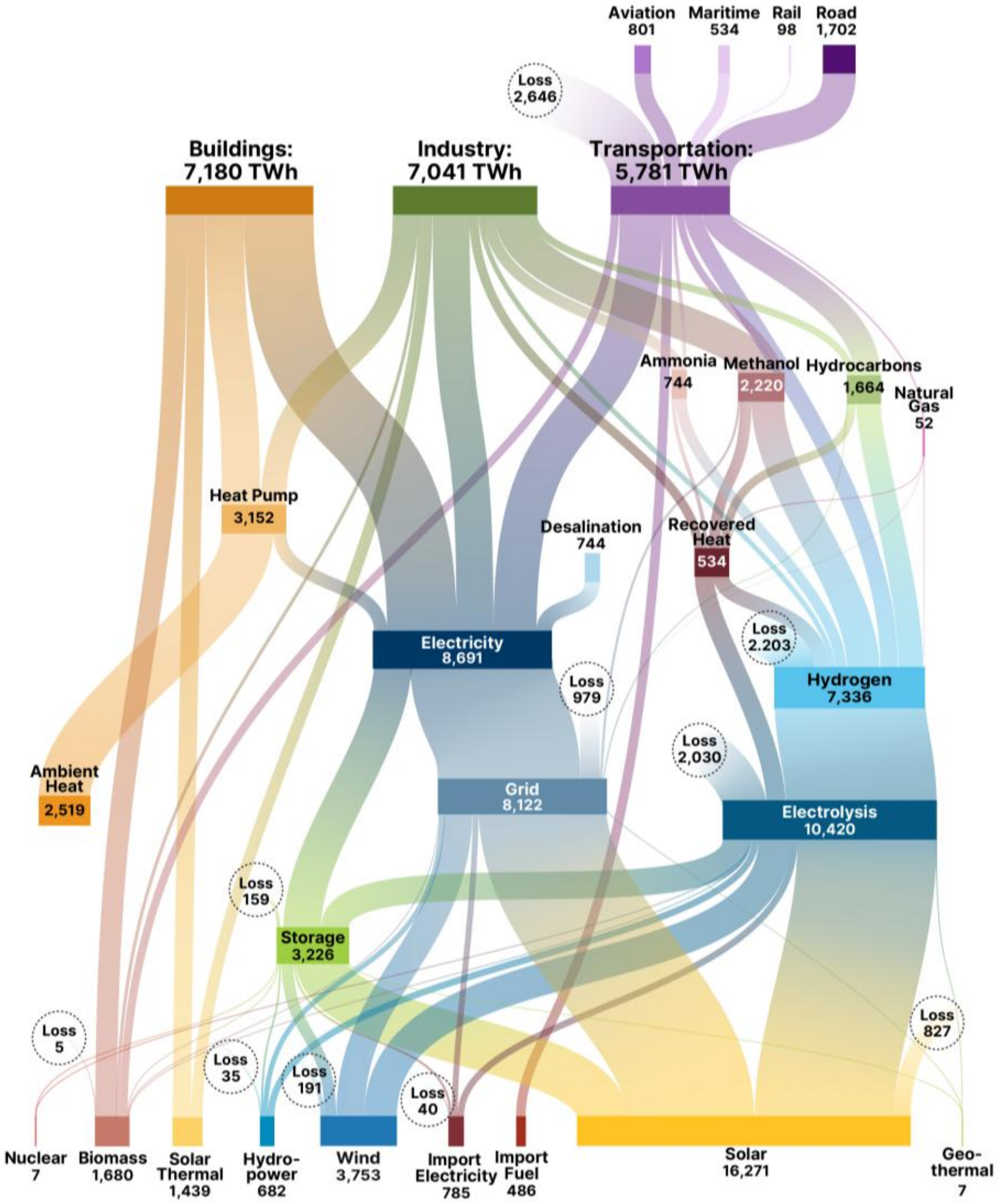

Fig. 3. End-user services Sankey diagram for the US for a 2050 100% renewable energy scenario from the LUT-ESTM model for North America.

The resulting Sankey diagram in this case shows a significantly increased reliance on solar energy and major growth and a high degree of coupling in intermediate energy carriers (e.g., electricity, e-fuels, and electricity storage). The level of solar energy in this scenario is driven by the relatively high degree of land availability, strong solar resource in the southern and western regions of the country and the impact of both realized and continued PV cost reductions [31]. A significant fraction of electricity in this scenario is used for electrolysis, representing a new indirect demand for electricity [32]. This coupling between excess electricity generation during peak PV production hours and flexible electrolysis is a key characteristic of power-to-X energy systems. Storage also plays a much larger role than in the current baseline.

The most notable changes in Fig. 3 regarding delivered services are the electrification and fuel diversification of the transportation sector and the growing use of heat pumps and ambient heat recovery to support building heating and cooling services. This results in a slightly different balance across end use demand (transportation 29%, industry 35%, buildings 36%), with a modestly inverted ordering from the 2025 baseline. In this scenario, demand on the electric grid is nearly double the 2025 level and electricity demand for electrolysis plays a major role, since this scenario projects a major shift to hydrogen as an intermediate fuel source for end use production of ammonia, methanol, and hydrocarbons to serve the industrial and transportation sectors.

## Assessing losses and end services efficiency

Although most conventional energy Sankey diagrams do track aggregated losses, we have attempted to separate them here at more specific and granular locations, such as in the conversion to intermediate energy carriers (e.g., generation of electricity). In the 2025 US system, for example, one sees that the greatest energy loss, where Carnot-limited combustion processes determine the efficiency of converting fuels into services across road, rail, maritime and aviation sectors. The second greatest loss occurs in the combined thermal cycle limits for production of electricity from fossil gas, nuclear and coal, which are specifically delineated.

In the 2050 LUT-ESTM scenario, the largest single source of energy loss remains at the transportation services point, driven by continued reliance on fuels and combustion for the maritime and aviation segments. However, the overall magnitude of energy loss in the transportation sector is significantly decreased, resulting from projected growth in electric vehicles and electrification of rail transport. Urbanization and other population dynamics will also affect the transportation sector, but the electrification of transport is generally a key factor in future high electrification scenarios. Another major difference in this scenario compared to the present is the increase in efficiency for both electricity generation and multi-sector use, resulting from the growth in solar and the increased use of electricity in buildings and industry. The flexibility that comes from increased storage is also an emerging dynamic, as evidenced in California when comparing the performance of the electrical grid in 2024 compared to 2023 [33].

To illustrate these overall trends, Fig. 4 shows the progression from primary energy inputs through losses at the conversion stages to major energy carriers and then to delivered services for each scenario. The overall efficiency, comparing the 2025 baseline and the LUT-ESTM 2050 scenario, moves from 55% to 66%. While both energy consumption and delivered services grow larger from today’s baseline, electrification and sector coupling allow more service delivery per unit of primary energy. This is a key factor in assessments of system optimization and future capital investment required to meet new and growing demands.

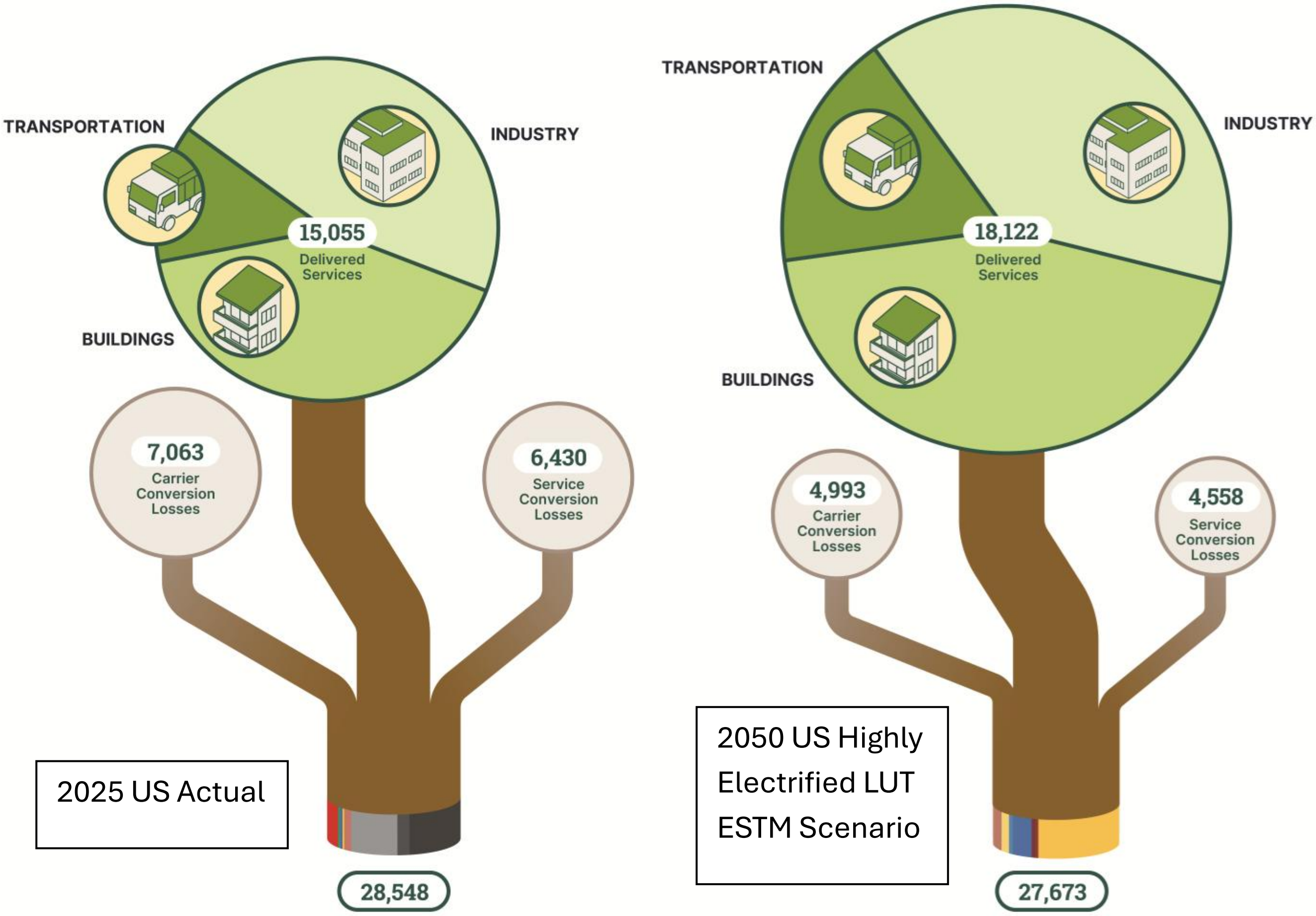

Fig. 4. Overall energy flow and end use comparisons for the 2025 baseline (left) and the 2050 LUT-ESTM scenario (right) identifying relative variations in carrier conversion losses, losses at service delivery, and delivered services. All units are TWh. Color palette at base reflects primary energy sources associated with the Sankey diagrams in Figs. 2 and 3.

Finally, we present a high-level approach for monitoring the end use efficiencies of various sectors, focusing again on delivered services. We selected two segments that lend themselves to this type of metric, transportation and buildings use, and defined metrics in terms of kWh/passenger mile, kWh/freight ton mile and then residential kWh/sq. ft. and commercial kWh/sq. ft. The approach was described in the Methods section and the metrics are presented in Table 2. Decreased consumption per delivery unit suggests increased overall system efficiency ratio of delivered services as a percentage of total input primary energy from all sources.

We performed the same analysis for two additional scenarios from the 2026 AEO – the high economic growth scenario and the high electricity demand scenarios, also included in Table 1. In most future scenarios, the impact of electrification in the transportation sector is clear, and most evident in the LUT 2050 scenario, with its high contribution from solar as a primary energy source. The AEO scenarios are more limited in their projections for solar and wind, though both the high economic growth and the high electricity demand do project increased vehicle electrification with resulting overall system efficiency impact. While it is always important to understand scenario assumptions in detail, these types of metrics, if commonly defined and repeated, could, over time, join cost and overall energy flows as ways to track system evolution over time and assess and compare future scenarios.

| **System/scenario** | | **Transportation** | | **Buildings** | |
| --- | --- | --- | --- | --- | --- |
| | **Overall Efficiency** | kWh/passenger mile<br>(kWh/pass km) | kWh/freight ton mile<br>(kWh/ fr t km) | kWh/sq. ft. residential<br>($kWh/m^2$) | kWh/sq/.ft. commercial<br>($kWh/m^2$) |
| **U.S. 2025 Actual (EIA)** | 0.53 | 0.24<br>(0.15) | 0.14<br>(0.087) | 15.6<br>(168) | 27.3<br>(294) |
| **U.S. EIA 2050 High Electricity Demand Scenario** | 0.58 | 0.22<br>(0.14) | 0.15<br>(0.093) | 11<br>(118) | 28<br>(301) |
| **U.S. EIA 2050 High Economic Growth Scenario** | 0.59 | 0.22<br>(0.14) | 0.15<br>(0.093) | 11<br>(118) | 24<br>(258) |
| **U.S. 2050 LUT - ESTM scenario** | 0.66 | 0.13<br>(0.083) | 0.055<br>(0.034) | 12.5<br>(134) | 14.6<br>(157) |

**Table 2**: Energy delivery metrics in terms of kWh required to provide relevant services (passenger miles, freight ton miles, building heating and electrical).

## Conclusions

This study has used 2025 EIA data for the U.S. energy system, along with a projected scenario for 2050 based on a high amount of solar energy and electrification, and framed each as a dynamic flow from primary resources through intermediate energy carriers and to the delivery of final services that ultimately drive demand. Shifting the reference unit from quads to terawatt-hours (TWh) emphasizes work rather than primary energy use and reinforces the importance of consumer needs and service outcomes in shaping efficiency metrics. Two primary loss categories – losses in the conversion to intermediate energy carriers and losses in the delivery of energy services – were defined in order to identify and congregate primary loss pathways and enable estimates of system and sector level efficiency and end service efficiency metrics.

As future technologies (e.g., coupled solar/storage, geothermal, smaller scale nuclear, space power) and future demands (e.g., data centers, drone delivery) evolve, future energy systems may become more complex and tightly interconnected, with increased coupling between intermediate energy carriers, such as electricity and manufactured fuels, and storage. This increased coupling can create new opportunities to optimize across sectors and better leverage a diverse range of energy supplies and meet demands with innovative approaches to energy system design. As this scenario comparison shows, there is substantial potential to improve efficiency throughout energy systems, delivering not only higher levels of service but also meaningful benefits for optimizing investment impact. A focus on the delivery of energy services with end use efficiency as a metric can also be valuable in helping integrate supply and demand side drivers into energy supply decision making.

While this work focused on two representative cases, future research could extend the framework to encompass a wider spectrum of energy system architectures, greater technology and end use granularity, and more complex interactions among carriers, transformations and end-use services. Through this work, we aim to stimulate a broader dialogue on how to both visually capture the rapid advancement of modern energy technologies and evolving demands and encourage the methodological evolution of the Sankey diagram to provide a clear and intuitive narrative to understand and communicate how shared resources are transformed into useful energy services for society.

## Methods

The input values for the 2025 Sankey diagram are presented in the Supplemental Section, referenced to the Counterfactual Baseline scenario Excel data table from the 2026 Annual Energy Outlook (table number and cell). Inputs for the 2050 scenario are also presented in the Supplemental Section, taken from the input data for the energy scenario in Ref. [28]. Note that minor discrepancies can exist due to rounding errors as well as identified discrepancies within the AEO data. Handling of export and import definitions can also vary depending on the scenario and date of publication of data and can contribute to minor discrepancies.

## Acknowledgements

This work was authored in part by the National Laboratory of the Rockies for the U.S. Department of Energy (DOE), operated under Contract No. DE-AC36-08GO28308. This work was supported by the Laboratory Directed Research and Development (LDRD) Program at the National Laboratory of the Rockies. The views expressed in the article do not necessarily represent the views of the DOE or the U.S. Government. The U.S. Government retains and the publisher, by accepting the article for publication, acknowledges that the U.S. Government retains a nonexclusive, paid-up, irrevocable, worldwide license to publish or reproduce the published form of this work, or allow others to do so, for U.S. Government purposes. The LUT authors appreciate the general support of LUT University and the internal support via the Green Renew research platform.

## Methods Supplemental Section

The classification and level of data aggregation for the inputs to the Sankey diagrams are a key part of the methods development. The input values for the 2025 Sankey diagram are summarized below, referenced to the Counterfactual Baseline scenario Excel data table from the 2026 Annual Energy Outlook (table number and cell). Inputs for the 2050 scenario are also presented, taken from the input data for the 2050 scenario published in Ref. [28]. Note that minor discrepancies can exist due to rounding errors as well as identified discrepancies within the AEO data. Handling of export and import definitions can also vary depending on the scenario and date of publication of data and can contribute to minor discrepancies.

In calculating overall efficiencies presented in Table 2, the relevant AEO data for the total inputs and delivered services are selected using the identified Table/Cell values for 2025 and then for the 2050 years in the U.S. EIA 2050 High Electricity Demand Scenario U.S. EIA 2050 High Economic Growth Scenario.

## 2025 Data from the 2026 AEO : Input to Sankey Diagram All values in TWh.

| | |
| --- | --- |
| Coal supply total [**2435**] | Table 1 C75 |
| Coal [**738**] Electricity | Table 8 C1278 |
| Coal [**2.9**] Buildings, commercial | Table 2 - only commercial C164 |
| Coal [**232**] Industry | Table 2 C185 |
| Coal [**1462**] Coal loss | Calculated supply – delivered |
| | |
| Biomass supply total [**1392**] | Table 1 C52 |
| Biomass [**45**] Electricity | Table 16 C2049 + C2050 |
| Biomass [**149**] Buildings | Table 17 C2091 + C2093 |
| Biomass [**706**] Industry | Table 1 C2097 + C2098 + C2099 |
| Biomass [**492**] Biomass loss | Calculated supply – delivered |
| | |
| Hydropower [**245**] Electricity | Table 16 C2047 |
| | |
| Wind [**465**] Electricity | Table 16 C2052 |
| | |
| Solar [**388**] Electricity | Table 16 C2051 |
| | |
| Geothermal [**15.7**] Electricity | Table 16 C2048 |
| Geothermal [**185**] Geothermal Loss | Calculated; based on 8.5% efficiency |
| | |
| Natural gas supply total [**10055**] | Table 1 C74 |
| Natural Gas [**2512**] Buildings | Table 2 C149 + C163 |
| Natural Gas [**2940**] Industry | Table 2 C181 |
| Natural Gas [**1816**] Electricity | Table 8 C1280 |
| Natural Gas [**26**] Transportation | Table 2 C207 |
| Natural Gas [**2787**] Natural Gas Loss overall | Calculated: supply – delivered |
| Natural Gas [**2762**] Natural gas power loss | Calculated: power gas – electricity |
| | |
| Nuclear supply [**2400**] | Table 1 C50 |
| Nuclear [**784**] Electricity | Table 8 C1282 |
| Nuclear [**1616**] Nuclear Primary Loss | Calculated: supply – electricity |
| | |
| Electricity [4519] Total net generation | Table 8 C1285 |
| Electricity [230] Direct use | Table 8 C1296 |
| | |
| Electricity [**2972**] Buildings | Table 2 C151 + C166 |
| Electricity [**1058**] Industry | Table 2 C189 |
| Electricity [**38**] Transportation | Table 2 C210 + C211 |
| Electricity [**452**] E service conversion loss | Inputs + direct use - services |
| | |
| Petroleum source [**10967**] | Table 1 C73 |
| Oil [**23**] Electricity | Table 8 C1279 |
| Oil [**574**] Buildings | Table 2 C148 + C162 |
| Oil [**7824**] Transportation | Table 2 C204 - C207 |
| Oil [**1970**] Industry | Table 2 C178 |
| Oil [**549**] Loss | Table 6 C947 plus 0.57(C210 +C211) |
| | |
| Transportation source total [**7888**] | Table 2 C204 + C 210 + C211 |
| Transportation [**1364**] Road | Calculated (see text Table 1) |
| Transportation [**61**] Rail | Calculated (see text Table 1) |
| Transportation [**157**] Marine | Calculated (see text Table 1) |
| Transportation [**358**] Aviation | Calculated (see text Table 1) |
| Transportation [**5948]** Loss | Source minus services |

## References for Table 1

https://www.hydrogen.energy.gov/docs/hydrogenprogramlibraries/pdfs/review20/ta034_ahluwalia_2020_o.pdf?Status=Master

(m) - Marine Ammonia: 52%
https://www.hydrogen.energy.gov/docs/hydrogenprogramlibraries/pdfs/review20/ta034_ahluwalia_2020_o.pdf?Status=Master

(n) - Marine Methanol: 50%
https://www.sustainable-ships.org/stories/2023/methanol-marine-fuel

(o) - Aviation Jet Fuel: 33%
http://large.stanford.edu/courses/2021/ph240/segal1/

(p) - Aviation Electric: 73%
http://large.stanford.edu/courses/2021/ph240/segal1/

(q) - Aviation Liquid Hydrogen: 45%
https://www.sciencedirect.com/science/article/pii/S0360319923009187

These derived output energies, or the usable movement energies from each transportation type, were divided by the reported passenger miles and tonne miles from each vehicle type under each scenario to establish the actual energy (discounting any input energy lost in conversion) it would take to move a passenger or tonne of freight one mile.